\documentclass[12pt]{article}
\usepackage{graphicx}
\usepackage[english]{babel}
\usepackage{amsmath}
\usepackage{anysize}
\usepackage{hyperref}
\usepackage[utf8]{inputenc}
\usepackage{comment}
\usepackage{multirow}
\usepackage{booktabs}
\usepackage{comment}
\usepackage{appendix}
\usepackage[utf8]{inputenc}
\usepackage{t1enc}
\usepackage{setspace}
\usepackage[normalem]{ulem}
\usepackage{indentfirst}
\usepackage{amsmath, amsthm, amssymb}
\usepackage{epstopdf}
\usepackage{subfigure}
\usepackage{appendix}
\usepackage[bottom]{footmisc}
\usepackage{float}
\usepackage{underlin}
\usepackage{fancyhdr}
\usepackage{epigraph}
\usepackage{authblk}
\usepackage{url}
\usepackage{rotating}
\marginsize{2cm}{2cm}{1.5cm}{1.5cm}
\usepackage{tikz}
\usepackage[
  backend=biber,
  bibstyle=phys,
  citestyle=numeric-comp,
  sorting=none,
  giveninits=true,
  maxbibnames=99,
  doi=false,
  isbn=false,
  url=false,
  eprint=true
]{biblatex}

\DeclareFieldFormat{labelnumberwidth}{\mkbibbrackets{#1}}

\newcommand{\navg}{\langle n \rangle}
\newcommand{\lnnavg}{\ln\langle n \rangle}
\newcommand{\Slnnavg}{S\left(\lnnavg\right)}
\newcommand{\ep}{ep}

\begin{document}

\title{Entropy and multiplicity in e-p and p-p collisions using high-energy QCD dipole cascades}

\author{Krzysztof Kutak$^{1}$, S\'andor L\"ok\"os$^{1,2,3}$}

\affil{\small\itshape
$^{1}$\textit{Institute of Nuclear Physics, Polish Academy of Sciences},\\
ul.~Radzikowskiego 152, 31-342 Krak\'ow, Poland \\
$^{2}$\textit{Hungarian University of Agriculture and Life Sciences} \\
M{\'a}trai {\'u}t 32., Gy{\"o}ngy{\"o}s, Hungary \\
$^{3}$\textit{E{\"o}tv{\"o}s Lor{\'a}nd University} \\
P{\'a}zm{\'a}ny P{\'e}ter s{\'e}t{\'a}ny 1/A, Budapest, Hungary
}

\date{\today}

\maketitle
\begin{abstract}
   We study entropy and multiplicity distributions in deep inelastic scattering and proton-proton collisions using the one-dimensional Mueller dipole model and its generalization. To compare different collision systems, we express the entropy as a function of the logarithm of the average multiplicity, $S(\ln\langle n\rangle)$. The models are compared to Deep Inelastic Scattering data measured by the H1 HERA Collaboration, and to LHC results from proton-proton collisions. The generalized model gives a better description. 
   %The fitted parameter $h$ is larger in DIS than in proton-proton collisions. 
   We also investigate deviations from the leading logarithmic behavior of entropy and use information measures related to relative entropy to quantify the statistical distinguishability between the two models.
\end{abstract}

\section{Introduction}
In recent years, there has been growing interest in applying methods and concepts from quantum information theory to study phenomena in high-energy physics, particularly in quantum chromodynamics (QCD). It has been proposed that the entanglement entropy of the proton constituents can be studied through deep inelastic scattering (DIS) \cite{Kharzeev:2017qzs}. In this process, the struck quark, which leaves the proton on a short time scale, remains color-entangled with the rest of the final-state particles, ensuring that the entire system is color neutral \cite{Kharzeev:2017qzs,Hentschinski:2026otq}. The resulting entropy, associated with loss of information about color, can be studied by relating the entropy of partons to that of the produced hadrons.
Detailed studies and theoretical developments motivated by the proposal \cite{Kharzeev:2017qzs} have largely confirmed its predictions in DIS \cite{Hentschinski:2021aux,Hentschinski:2023izh,Hentschinski:2024gaa} and proton-proton collisions \cite{Kharzeev:2017qzs,Tu:2019ouv,Kutak:2025syp}.
More recently, Monte Carlo simulations have shown that the dominant contribution to entropy comes from initial-state radiation, which is associated with resolving the parton density distribution of the proton \cite{Hentschinski:2025pyq}. This suggests that the main contribution to the production of entropy is directly related to the partonic content of the proton and the loss of information on color degrees of freedom during hadronization \cite{Hentschinski:2021aux,Hentschinski:2022rsa,Hentschinski:2023izh}.
The entropy of the proton is also of interest in a broader context. Recently, it has been conjectured that the thermal entropy of quarks and gluons in the early Universe was transformed into the entanglement entropy of proton constituents \cite{Kharzeev:2026inq}. A review of ideas linking the thermodynamic entropy of the proton with its entanglement entropy has been presented in \cite{Kutak:2023cwg}. For other studies addressing entropy and entanglement in high-energy collisions, see Refs.~\cite{Kutak:2011rb,Peschanski:2012cw,Stoffers:2012mn,Liu:2022bru,Liu:2022ohy,Liu:2023eve,Kovner:2015hga,Dumitru:2022tud,Hagiwara:2017uaz,Berges:2017hne,Ehlers:2022oal,Cheskis:2025mrs,Ouchen:2026ymw,Golec-Biernat:2025hwa,Chachamis:2023omp,Kharzeev:2021nzh,Kharzeev:2026jkq,Kou:2022dkw,Kou:2026zdn,Fucilla:2026mkg,Fucilla:2026oal,Cheng:2025zaw,Cheng:2026ktp}.

In the present paper, we continue our study of entropy production in high-energy collisions using the generalization of the one-dimensional Mueller model proposed in Ref.~\cite{Caputa:2024xkp}. Motivated by the study of entropy production in DIS by Kharzeev and Levin \cite{Kharzeev:2017qzs}, our goal is to use this model to provide an effective description of the experimental data.
In Ref.~\cite{Kutak:2025tsx}, we applied it to describe the entropy inferred from $pp$ multiplicity data collected by different experiments at Tevatron and LHC. In the present paper, we extend our analysis to both $ep$ and $pp$ data with the aim of identifying universal features. However, comparing results from different experiments presents a conceptual challenge. We address this difficulty by expressing the entropy as a function of the logarithm of the average multiplicity, $\lnnavg$, which allows us to use the available data spanning a wide range of rapidities in $pp$ collisions \cite{Kutak:2025tsx}.
Furthermore, we investigate whether the same relation between entropy and $\ln\langle n\rangle$ can serve as a discriminating observable to determine which model more accurately describes the entropy inferred from HERA multiplicity data \cite{H1:2020zpd}.
We also compare the data with the results obtained using the one-dimensional Mueller model \cite{Mueller:1994gb} and evaluate the relative entropy between the two models, taking the Mueller model as a reference. This allows us to quantify the distinguishability of the two models and assess the additional information encoded in the generalized model relative to the original Mueller model.
Our main result is that the generalized model describes data in $ep$ and $pp$ more accurately than the original one. 
Furthermore, the comparison between the DIS results presented in this paper and the $pp$ results allows us to investigate the dependence of the parameter of the model which is characterized by conformal weight $h$ \cite{Caputa:2024xkp} on the collision system. In the multiplicity distribution, this parameter determines the shape of the negative binomial distribution through the relation $k=2h$. As will be shown in Sec.~\ref{sec:models}, it is the only free parameter in the fit to the $\Slnnavg$ data.

The paper is organized as follows. In Sec.~\ref{sec:models}, we briefly review the models and evaluate their relative entropy. In Sec.~\ref{sec:data}, we describe the fitting procedure and the data sets used in our analysis and present our results. We conclude in Sec.~\ref{sec:conclusions}.

\section{Hadronic cascade models}
\label{sec:models}
The multiplicity of partons produced in high-energy collisions can be modeled 
by cascade equations that describe the branching of partons as the evolution 
progresses. The Mueller dipole model provides a realization of this in terms of dipole evolution \cite{Mueller:1994gb}. It can 
be formulated as a system of integro-differential equations describing the 
fluctuation of a virtual photon into a quark--antiquark pair and the 
subsequent development of a gluon cascade \cite{Mueller:1994gb}. In the large-$N_c$ approximation, 
gluons can be represented in color space by quark--antiquark pairs.
A convenient form of the evolution equation was obtained in Ref.~\cite{Levin:2003nc}, where it is written as a system of coupled equations 
for multiplicity probabilities that depend on rapidity $y$ and transverse 
coordinates $\{r\}$:
\begin{equation}
\frac{\partial p_n(y,\{r\})}{\partial y}
= \sum_m K \otimes p_m(y,\{r\}),
\label{eq:LLeq}
\end{equation}
where $K$ represents the evolution kernel.

Although Eq.~\eqref{eq:LLeq} has recently been solved in Ref.~\cite{Hentschinski:2026otq}, the one-dimensional (1D) reduction of the dipole model~\cite{Mueller:1994gb,Levin:2003nc,Kharzeev:2017qzs} and its generalizations remain relevant for studying the global properties of multiplicity distributions and establishing relations between the proton structure and the properties of final states 
\cite{Kharzeev:2017qzs,Hentschinski:2025pyq,Kutak:2025syp}. 
In particular, in the seminal paper Ref.~\cite{Kharzeev:2017qzs}, this reduction was used to propose a relation between entropy and the partonic content of the proton.

The baseline description of the $\Slnnavg$ data in $pp$ collisions was provided by the 1D model. The corresponding cascade equation reads
\begin{align}
    \partial_y P_n(y) = -\lambda n P_n(y) 
    + (n-1)\lambda P_{n-1}(y),
\label{eq:Mueller_model}
\end{align}
and its solution is
\begin{align}
    P_n(y)=\frac{1}{C}e^{-\lambda y}
    \left(1-\frac{1}{C}e^{-\lambda y}\right)^{n-1},
\label{eq:MartinSol}
\end{align}
where the parameter $C$, introduced in Ref.~\cite{Hentschinski:2022rsa}, 
determines the initial mean multiplicity. For the initial condition 
$P_n(0)=\delta_{n1}$, corresponding to a single dipole at $y=0$, 
one obtains $C=1$. The solution given in Eq.~\eqref{eq:MartinSol} 
is a geometric distribution with $p=\frac{1}{C}e^{-\lambda y}$ 
and support starting at $n=1$.

A generalized cascade equation was proposed in 
Ref.~\cite{Caputa:2024xkp}:
\begin{align}
    \partial_y P_n(y){=-}\lambda (n{+}2h) P_n(y) 
    {+}\lambda (n{-}1{+}2h)P_{n-1}(y),
\label{eq:CK}
\end{align}
where the parameter $h$ controls the shape of the multiplicity distribution, 
effectively accounting for deviations from the original cascade.
\footnote{More formally, the parameter $h$ is the conformal weight 
characterizing a representation of the $SL(2,\mathbb{R})$ group. 
The evolution is generated by a boost-like Hamiltonian.}

For $h=1/2$, the generalized equation reduces to the original cascade 
equation after shifting the multiplicity index, $n\to n+1$, as was 
explicitly shown in Ref.~\cite{Kutak:2025tsx}.

In the following sections, however, we use the version of the 1D model 
that allows for zero-multiplicity events and is obtained directly from 
Eq.~\eqref{eq:CK} by setting $h=1/2$. We refer to this version as the 
Mueller model. This choice is motivated by the fact that, in the present 
study, we describe entropy of hadron rather than parton multiplicities and this is justified by the studies \cite{Hentschinski:2021aux,Hentschinski:2022rsa,Hentschinski:2024gaa} suggesting that the entropy is conserved in parton hadron transition. Allowing 
for zero-multiplicity events effectively accounts for the possibility 
that no hadrons are detected within a given experimental acceptance 
\cite{Kutak:2025syp,Hentschinski:2026otq,H1:2020zpd}.

The solution of the generalized equation, for the initial condition 
$P_n(0)=\delta_{n0}$, takes the form of a negative binomial distribution 
(NBD),
\begin{align}
    P_n(y)=\frac{\Gamma(2h+n)}{n!\Gamma(2h)}
    p^{2h}\left(1-p\right)^n,
\label{eq:NBD_solution}
\end{align}
where $p=\frac{1}{C}e^{-\lambda y}$ has been introduced for convenience and we set $C=\lambda$. When expressed in terms of the mean multiplicity, 
the generalized model contains a single fit parameter, $h=k/2$, 
where $k$ is the dispersion parameter of the NBD. 
In the $pp$ analysis \cite{Kutak:2025tsx}, this parameter was found 
to be $h=0.92$. If particles are produced independently at a fixed 
mean multiplicity that varies on an event-by-event basis according 
to a gamma distribution, values of $h>1/2$ can naturally arise.
\footnote{This is referred to as a Poisson--Gamma mixture in the 
statistical literature; see also 
Refs.~\cite{Szwed:1987vj,Lokos:2025cbu}.}
Approximate cascade models incorporating recombination effects and 
transitions to the vacuum can also yield $h>1/2$ values 
\cite{Kutak:2025syp}.

Event-by-event fluctuations in the mean multiplicity can provide 
a qualitative expectation for the ordering of the parameter $h$ 
in different collision systems. The variance is given by
\begin{align}
\mathrm{Var}(n) = \navg + \frac{\navg^2}{2h},
\end{align}
so that, at a fixed mean multiplicity, larger values of $h$ lead 
to a distribution closer to the Poisson distribution, implying 
weaker multiplicity correlations. Conversely, smaller values of 
$h$ correspond to broader tails and stronger multiplicity fluctuations. 
In fact, the H1 Collaboration uses $1/(2h)\equiv1/k$ as a measure of correlations 
in Ref.~\cite{H1:1996ovs}. Due to impact-parameter variations and the 
larger contribution from soft processes, stronger event-by-event 
fluctuations may be expected in $pp$ than in $ep$ collisions. 
Based on this argument, we expect $h_{pp}<h_{ep}$.

In this paper, we study the Shannon entropy as a function of the 
logarithm of the mean multiplicity, $\ln\langle n\rangle$, with 
particular emphasis on the generalized cascade model. 
The representation of the entropy as $\Slnnavg$ was introduced 
in Ref.~\cite{Kutak:2025tsx}. This choice is motivated by the 
relation between entropy and mean multiplicity, which is manifest 
in the expression obtained for the geometric distribution with 
support starting at $n=1$:
\begin{align}
    S(y) = \navg \lnnavg 
    - (\navg - 1)\ln(\navg - 1).
\label{eq:Sgeom}
\end{align}
For the distribution with support starting at $n=0$, the corresponding 
expression reads
\begin{align}
    S(y) = (\navg+1)\ln(\navg+1)-\navg\lnnavg.
\label{eq:Sgeom0}
\end{align}
Both expressions yield, for large $\navg$, the asymptotic relation 
\cite{Kharzeev:2017qzs,Hentschinski:2023izh}
\begin{align}
    S(\navg) \approx \ln(\navg)+1,
\label{eq:universal}
\end{align}
providing further motivation for our study of deviations from 
the asymptotic logarithmic dependence associated with the 
maximally mixed state \cite{Kharzeev:2026jkq}.

There is no known elementary closed-form expression for the 
entropy of the NBD. However, approximate and implicit expressions 
can be derived \cite{arXiv:1708.06394,Lokos:2026nrb}. 
The contribution to entropy production can also be expressed 
in terms of a dynamical equation describing the entropy current 
associated with transitions from state $n$ to state $n+1$ 
over a small rapidity interval. The detailed derivation is presented 
in Appendix~\ref{sec:appendix1}.

\section{Comparison to DIS data and $pp$ analysis revisited}
\label{sec:data}

We compare the model calculations of $\Slnnavg$ with the entropies and mean multiplicities extracted from charged-particle multiplicity distributions measured by the H1 Collaboration in $\ep$ deep inelastic scattering~\cite{H1:2020zpd}. In particular, we focus on measurements performed within a fixed rapidity window, in four bins of photon virtuality $Q^2$ and four bins of Bjorken-$x$. The corresponding $\Slnnavg$ values can be obtained from the data tables published in Refs.~\cite{H1:2020zpd,hepdata.102570}.

The uncertainties of the entropy and mean multiplicity are also provided in Refs.~\cite{H1:2020zpd,hepdata.102570}. As in the previous analysis, both uncertainties are included in the definition of $\chi^2$, which is given by

\begin{align}
    \chi^2 = \sum_{i=1}^N \frac{(y_i-f(x_i))^2}{\delta y_i^2 + \left(\frac{\partial f(x_i)}{\partial x}\delta x_i\right)^2},
\label{eq:chi2}
\end{align}
where $y_i$ denotes the entropy $S_h$ at the $i$th data point, $f(x_i)$ is the corresponding model prediction evaluated at $x_i=\lnnavg$, and $\delta x_i$ and $\delta y_i$ are the uncertainties of $\lnnavg$ and $S_h$, respectively. The derivative $\frac{\partial f(x_i)}{\partial x}$ is evaluated numerically. The minimization is performed using the CERN Minuit2 package~\cite{ROOT}.

\begin{figure}[t!]
    \centering
    \includegraphics[width=0.5\textwidth]{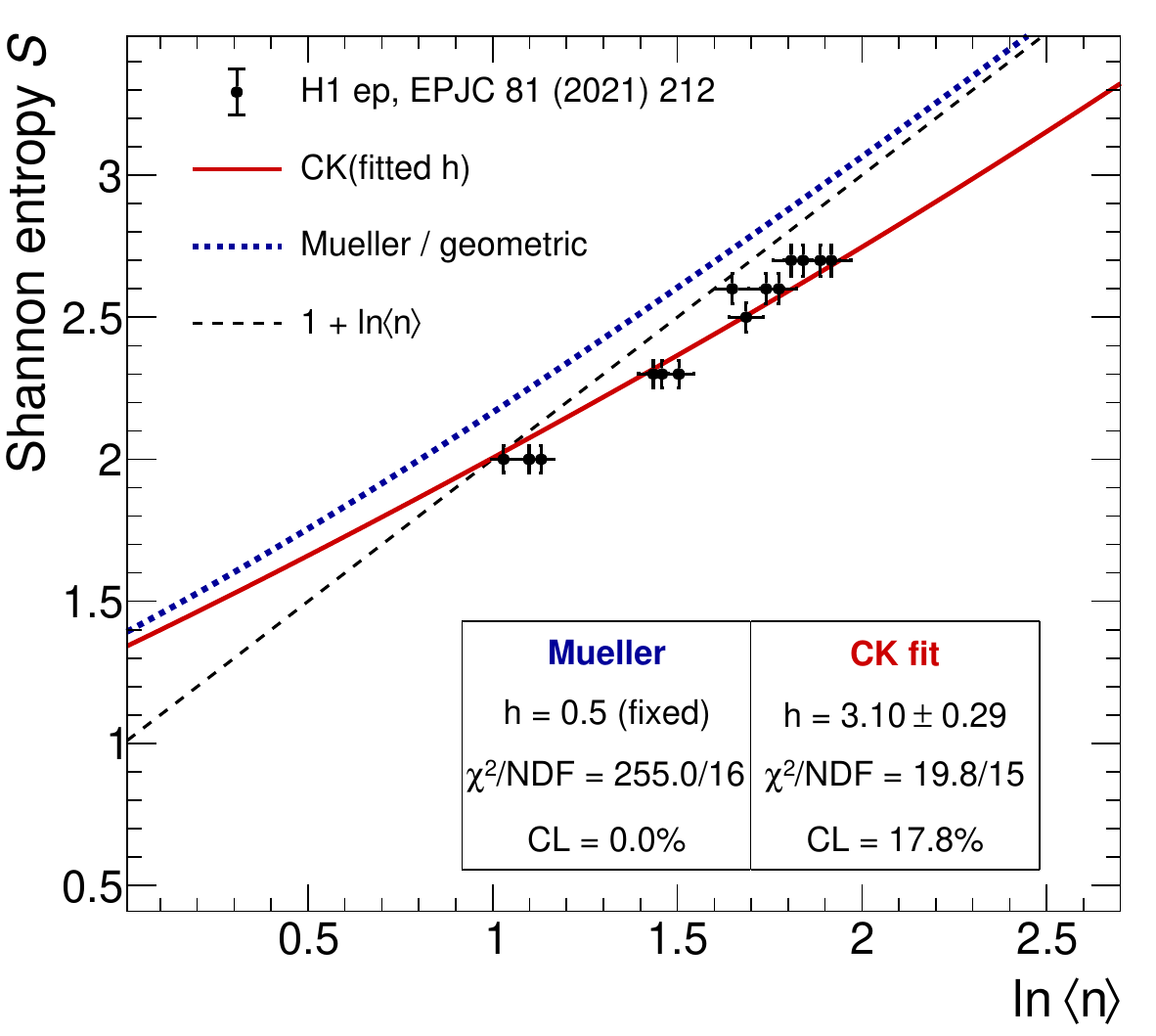}
    \caption{Fit of the generalized model to the HERA data described in Sec.~\ref{sec:data}. The Mueller model is incompatible with the data for either choice of support, whereas the generalized model provides a good description.}
    \label{fig:model_fit}
\end{figure}

In Ref.~\cite{Kutak:2025tsx}, we analyzed data collected at different collision energies by various experiments, involving multiplicity distributions with different supports. Here, we analyze a single data set, so that only the evaluation and minimization of $\chi^2$ are required. Furthermore, with the parameter $C$ fixed as described in Sec.~\ref{sec:models}, only the generalized model contains a free fit parameter.
For the generalized model, we determine the optimal value of the parameter $h$. The fit results, the goodness of fit, and the fitted value of $h$ with its uncertainty are shown in Fig.~\ref{fig:model_fit}, together with the predictions of the Mueller model. The latter does not provide a satisfactory description of the data, whereas the generalized model yields a significantly higher confidence level. The two models also differ substantially in their asymptotic entropy values at a given mean multiplicity.

\begin{figure}[t!]
    \centering
    \includegraphics[width=0.5\textwidth]{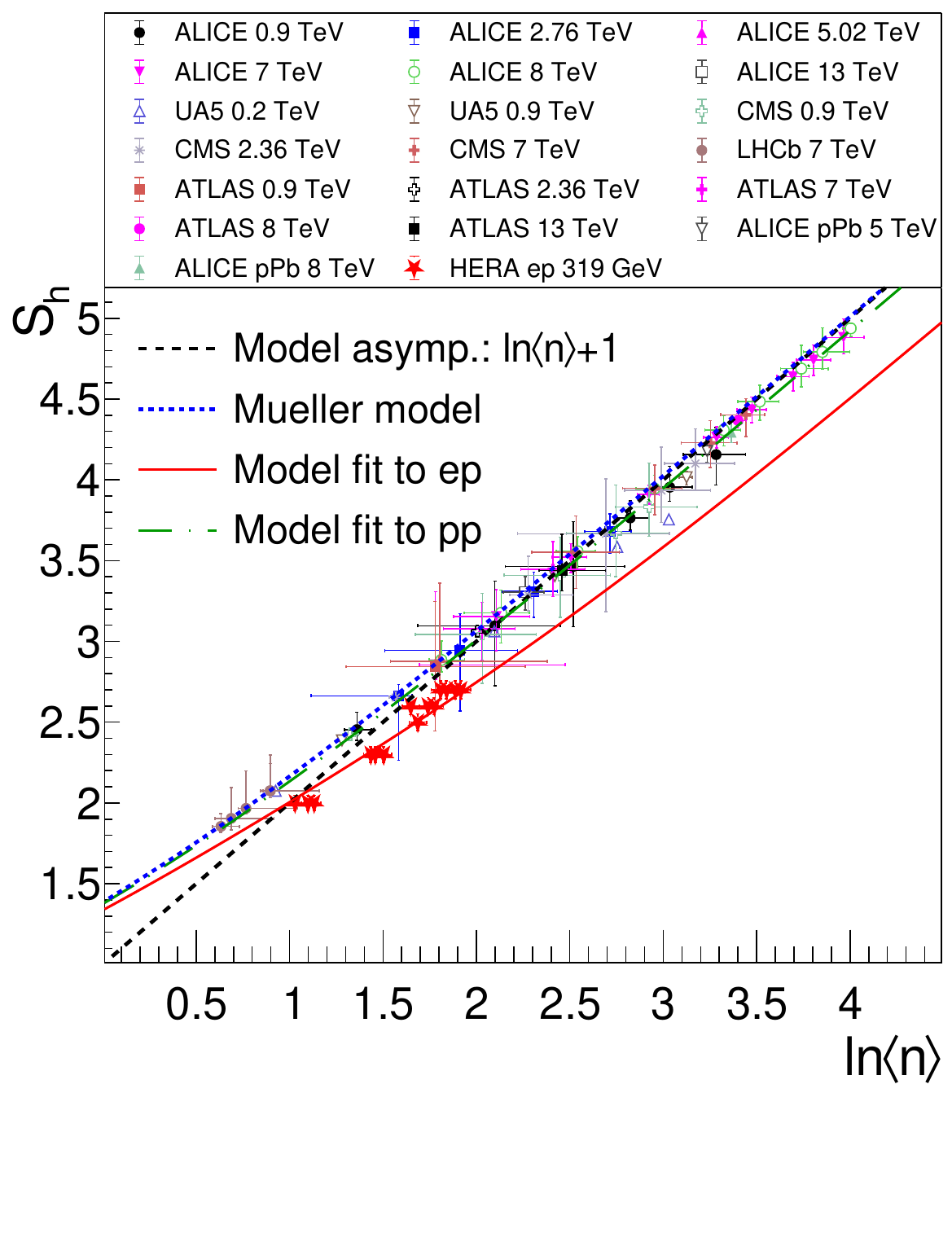}
    \caption{Comparison of the $ep$ and $pp$ results.}
    \label{fig:S_comp_pp_ep}
\end{figure}

In Fig.~\ref{fig:S_comp_pp_ep}, we compare the DIS results with those obtained in the previous analysis of $pp$ collisions \cite{Kutak:2025tsx}. The fitted value of $h$ is substantially larger for $ep$ than for $pp$ collisions, with $h_{ep}=3.10$ and $h_{pp}=0.92$, in agreement with the qualitative argument presented in Sec.~\ref{sec:models}. Both values differ from $h=1/2$, corresponding to the original cascade.

The ordering of the fitted values is consistent with the stronger multiplicity fluctuations expected in $pp$ collisions due to impact-parameter variations and the interplay of soft and semi-hard processes. In particular, collisions at large impact parameters are predominantly governed by soft interactions. However, the parameter $h$ is also sensitive to the kinematic acceptance and event selection \cite{Moriggi:2024tiz}, so this ordering should not be regarded as universal.

\begin{figure}
    \centering
    \includegraphics[width=.5\linewidth]{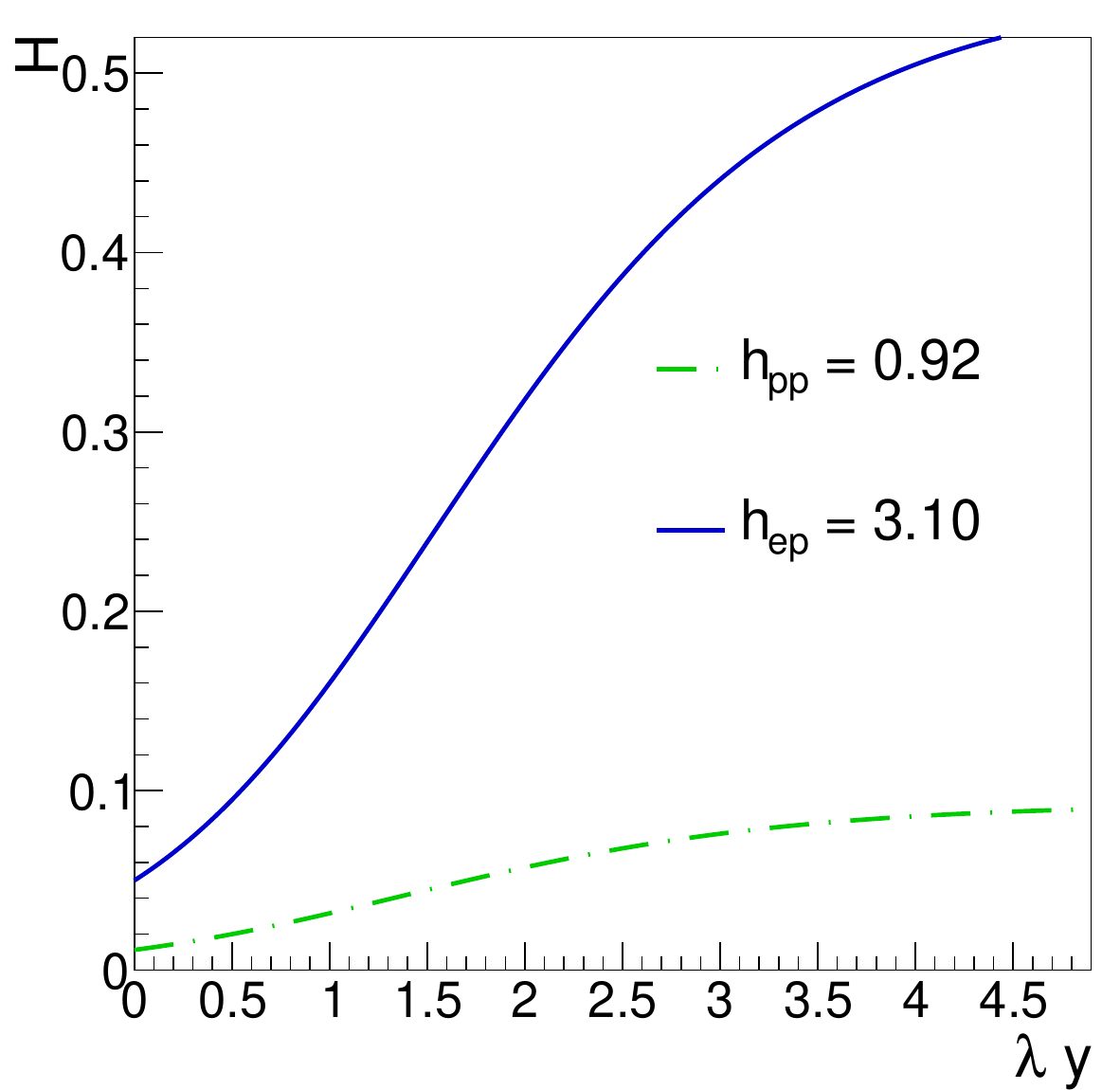}
    \caption{Kullback--Leibler divergence of the generalized model relative to the Mueller model, evaluated for the values of $h_{ep}$ and $h_{pp}$ obtained from the fits. The results for different collision systems and choices of support are shown. For fixed values of $h$, the divergence approaches a plateau at large rapidities.}
    \label{fig:KL_comparison}
\end{figure}

To further quantify the properties of the generalized cascade model, we consider the following two information-theoretic quantities:

\begin{itemize}

\item The entropy remainder

\begin{align}
    R_h=S_h-\lnnavg.
    \label{eq:Rhqun}
\end{align}

This quantity is obtained by subtracting from the Shannon entropy its leading logarithmic contribution in the large-multiplicity limit. It thus allows us to investigate the sensitivity of the entropy to subleading contributions.

In the KNO scaling limit, the quantity $R_h$ coincides with the differential entropy of the KNO scaling function, as shown in Ref.~\cite{SIMAK1988159} and elsewhere. In Fig.~\ref{fig:R_data}, we show $R_h$ as a function of $\lnnavg$. The overall behavior of this quantity is similar in $ep$ and $pp$ collisions, with the $ep$ results suggesting that the entropy is largely dominated by the leading logarithmic contribution. For comparison, we also show the results obtained with the Mueller model. Although it reproduces the qualitative trend of the entropy in Fig.~\ref{fig:model_fit}, the subtraction of the leading logarithmic contribution in Fig.~\ref{fig:R_data} makes its deviation from the data more apparent, clearly favoring the generalized model.

\begin{figure}
    \centering
    \includegraphics[width=0.5\textwidth]{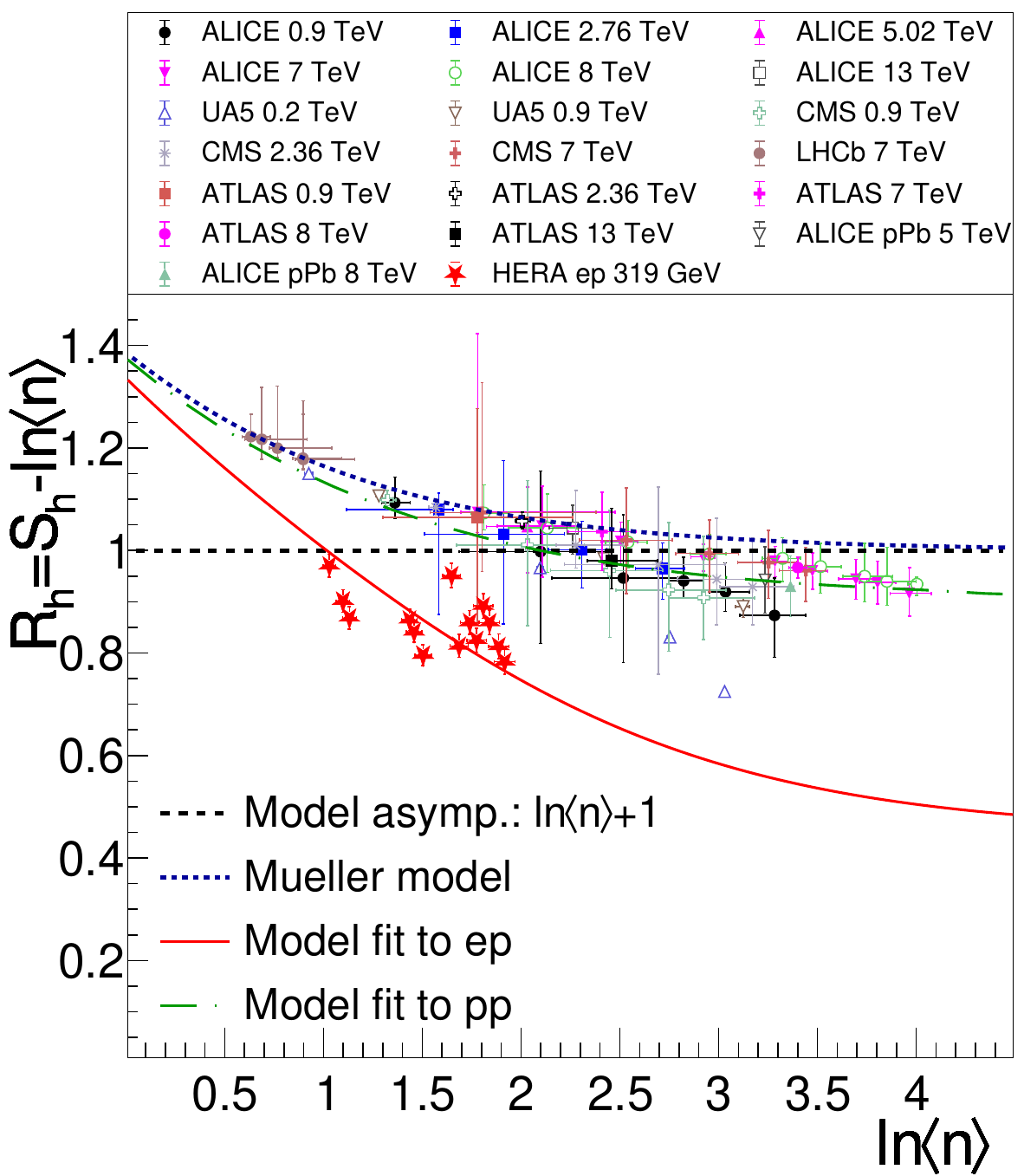}
    \caption{Entropy remainder $R_h$ as defined in Eq.~\eqref{eq:Rhqun}. In the KNO scaling limit, this quantity coincides with the entropy of the KNO scaling function.}
    \label{fig:R_data}
\end{figure}

\item The Kullback--Leibler (KL) divergence

\begin{align}
    H = \sum_n P(n)\ln\left(\frac{P(n)}{Q(n)}\right),
\label{eq:rel_entropy}
\end{align}

where, in our analysis, $Q(n)$ represents the multiplicity distribution of the Mueller model, while $P(n)$ is the distribution of its generalization. This information measure quantifies the statistical distinguishability of $P(n)$ from the reference distribution $Q(n)$; see also Ref.~\cite{Bondarenko:2026qkv}.

The KL divergence of the generalized model relative to the reference distribution, evaluated for the fitted values $h_{ep}$ and $h_{pp}$, is shown in Fig.~\ref{fig:KL_comparison}. In both cases, the divergence approaches a plateau at large rapidities, with

\begin{align}
    H_{h=0.92}(\lambda y)&\rightarrow0.09, \\
    H_{h=3.10}(\lambda y)&\rightarrow0.55.
\end{align}

Both limiting values are derived explicitly from the definition of relative entropy in Eq.~\eqref{eq:rel_entropy}, as shown in Appendix~\ref{sec:appendix2}. The larger value of the KL divergence for $ep$ collisions indicates that more information is lost when using the Mueller model instead of the generalized model. For the $pp$ case, the smaller asymptotic value of the divergence reflects the similarity of the two multiplicity distributions in the large-multiplicity limit.

\end{itemize}

\section{Conclusion and discussion}
\label{sec:conclusions}
We investigated 1D dipole cascade models describing the linear evolution 
of multiplicity distributions. We compared the models with the available 
DIS data measured by the H1 Collaboration and found that the generalized 
model proposed in Ref.~\cite{Caputa:2024xkp}, whose solution takes the form of an NBD, provides a better description of the entropy and entropy remainder inferred from 
$ep$ and $pp$ multiplicity data. This conclusion is consistent with 
our earlier findings and with the fact that experimental multiplicity 
distributions are often parametrized using an NBD. However, such 
parametrizations typically require different parameter values across 
$Q^2$ bins, and a single set of parameters does not provide a satisfactory 
description of the $ep$ multiplicity distributions for the considered 
kinematic cuts and event selection.

Our goal was to investigate which of the models provides a better 
description of coarse-grained quantities such as entropy and the entropy 
remainder, and to quantify the difference between the models using the 
Kullback--Leibler divergence. By expressing the entropy as a function 
of the logarithm of the mean multiplicity, we were able to compare 
different collision systems without specifying the explicit dependence 
of the mean multiplicity on the evolution variable.

To investigate differences between the models beyond the $\ln\langle n\rangle$
behavior of the entropy, we considered the decomposition given in Eq.~\eqref{eq:Rhqun}.
While the leading logaritmic in multiplicity contribution is universal within the 
class of models considered, the remaining contribution depends on the 
parameter $h$ and is therefore sensitive to multiplicity correlations 
and fluctuations (see also 
\cite{Kharzeev:2026jkq,Hentschinski:2026otq,Liu:2023eve}). 
In the large-multiplicity limit, $R_h$ coincides with the entropy 
of the KNO scaling function. Our analysis shows that this quantity 
allows us to better distinguish between the models and reveals 
substantially larger deviations from the predictions of the Mueller 
model in $ep$ than in $pp$ collisions.
Subtracting the leading contribution allows us to 
distinguish between models that exhibit the same leading asymptotic 
behavior but differ in the underlying multiplicity distributions.

We determined the parameter $k=2h$ of the generalized model and 
compared it with the value previously obtained from $pp$ 
data. In agreement with our expectations based on event-by-event 
fluctuations of the collision geometry, we found that 
$k_{pp}<k_{ep}$. This ordering is consistent with stronger 
relative multiplicity fluctuations in $pp$ collisions than in DIS. 
However, the extracted values of $h$ are also sensitive to 
kinematic acceptance and event selection, and this ordering should 
therefore not be regarded as universal. The differences between the models were further quantified by 
calculating the Kullback--Leibler divergence. In both collision 
systems, the divergence approaches a finite value in the 
large-multiplicity limit. The substantially larger value obtained 
for $ep$ collisions indicates that more information is lost 
when using the original dipole model instead of its generalization. This is supported also by the fact that the NBD gives a better description of experimentally measured  multiplicities than the geometric distribution.

Our results give further evidence that the relation between entropy and mean 
multiplicity exhibits universal features, while deviations from 
the leading logarithmic behavior in mean multiplicity carry information about the 
properties of the collision system. The generalized cascade model 
provides an effective description of these deviations in terms 
of a single parameter.

\section*{Acknowledgment}
We would like to thank K. Golec-Biernat, M. Hentschinski, H. Jung, W. Placzek, M. Rohrmoser, M. Praszalowicz and J. Otwinowski for stimulating discussions.

\appendix

\section{Evolution equation for entropy}
\label{sec:appendix1}

In this work, we investigate the Shannon entropy calculated from 
charged-particle multiplicity distributions. The cascade equations 
allow us to study the evolution of entropy. To obtain an evolution 
equation for the Shannon entropy, 
we differentiate it with respect to the rapidity variable $y$, 
use probability conservation, and shift the summation index in the 
gain term of Eq.~\eqref{eq:CK}. This yields
\begin{align}
\frac{dS}{dy}=\lambda\sum_{n=0}^\infty(n+2h)P_n
\ln\frac{P_n}{P_{n+1}}.
\label{eq:entropy-current}
\end{align}
This is an exact and general equation for the entropy current of 
a system described by Eq.~\eqref{eq:CK}. The sum can be partially 
evaluated by substituting the solution given in 
Eq.~\eqref{eq:NBD_solution}. The ratio of probabilities entering 
the logarithm is given by 
$P_{n+1}/P_n=(n+2h)(1-e^{-\lambda y})/(n+1)$, which yields
\begin{align}
\frac{dS}{dy} = -2h\lambda e^{\lambda y} 
\ln\!\left(1-e^{-\lambda y}\right) 
+ \lambda \left\langle (n+2h)\ln\! 
\left(\frac{n+1}{n+2h}\right) \right\rangle .
\label{eq:entropy-general}
\end{align}
where $\langle f \rangle =\sum_{n=0}^\infty f P_n(y)$. 
This is an exact evolution equation, although it is not generally 
closed in $S$. The second term represents an additional contribution 
to the entropy current of the generalized model and vanishes in 
the Mueller limit, $h=1/2$.

\section{Derivation of the asymptotic values of the KL divergence}
\label{sec:appendix2}

We compare two NBDs at the same mean multiplicity $\mu$, taking 
the distribution with $k_{\mathrm{ref}}=1$ as a reference:
\begin{equation}
P_n=\mathrm{NBD}(n;\mu,k),\quad 
Q_n=\mathrm{NBD}(n;\mu,1),\quad
H_k(\mu)=\sum_{n=0}^\infty P_n\ln\frac{P_n}{Q_n}\geq 0.
\end{equation}

For fixed $1<k=2h<\infty$ and in the large-multiplicity limit, 
$\mu\to\infty$, the sum approaches the KL divergence of the 
two gamma distributions corresponding to the KNO scaling functions:
\begin{align}
H_k(\mu)\longrightarrow
\int_0^\infty\Psi_k(z)
\ln\frac{\Psi_k(z)}{\Psi_1(z)}\,dz
=\ln\frac{\Gamma(1)}{\Gamma(k)}+\ln k
+(k-1)\psi(k)+1-k,
\label{eq:gammaKL}
\end{align}
where $\psi(k)$ is the digamma function.
Substituting the fitted values of $k=2h$ into this expression, 
we obtain
\begin{align}
    H_{h=0.92}(\mu)&\rightarrow0.09 
    \hspace{1cm} {\rm for}\hspace{0.2cm}pp,\\
    H_{h=3.10}(\mu)&\rightarrow0.55 
    \hspace{1cm} {\rm for}\hspace{0.2cm}ep.
\end{align}

\printbibliography

\end{document}